\documentclass[%
 aip,
 amsmath,amssymb,
 reprint,%
 showkeys
]{revtex4-1}

\usepackage{graphicx}
\usepackage{dcolumn}
\usepackage{bm}

\usepackage[utf8]{inputenc}
\usepackage[T1]{fontenc}
\usepackage{mathptmx}
\usepackage{etoolbox}
\usepackage{CJKutf8}

\usepackage{color}

\makeatletter
\def\@email#1#2{%
 \endgroup
 \patchcmd{\titleblock@produce}
  {\frontmatter@RRAPformat}
  {\frontmatter@RRAPformat{\produce@RRAP{*#1\href{mailto:#2}{#2}}}\frontmatter@RRAPformat}
  {}{}
}%
\makeatother
\begin{document}


\title[Determination of sub-shock formation boundaries in a binary mixture]{
Determination of sub-shock formation boundaries in a binary mixture of polyatomic gases via shock-fitting physics-informed neural networks
}
\author{Eisei Mogi  (\begin{CJK}{UTF8}{ipxm}茂木瑛聖\end{CJK})}
\affiliation{ 
Department of Mathematical Information Engineering, College of Industrial Technology, Nihon University, 1-2-1 Izumi-cho, Narashino, Chiba, 275-8575, Japan
}%
\author{Haruka Matsumoto (\begin{CJK}{UTF8}{ipxm}松本悠\end{CJK})}%
\affiliation{%
Department of Creative Engineering, 
National Institute of Technology, Kitakyushu College, 5-20-1 Shii, Kokuraminamiku, Kitakyushu, Fukuoka, 802-0985, Japan
}%
\author{Shigeru Taniguchi (\begin{CJK}{UTF8}{ipxm}谷口茂\end{CJK})$^*$}
 \email{taniguchi.shigeru@nihon-u.ac.jp}
\affiliation{ 
Department of Mathematical Information Engineering, College of Industrial Technology, Nihon University, 1-2-1 Izumi-cho, Narashino, Chiba, 275-8575, Japan
}%

\date{\today}

\begin{abstract}
Sub-shock formation in a binary mixture of polyatomic gases involves a sonic singularity where continuous profiles break down above a critical Mach number. Using shock-fitting physics-informed neural networks with conserved first integrals and two-stage Adam--self-scaled Broyden optimization, we resolve the shock structure across this singularity without numerical diffusion. 
We observe an approximately linear dependence of the nascent sub-shock amplitude on the upstream Mach number over a numerically accessible near-critical range. Exploiting this effective scaling behavior, we accurately estimate the critical Mach number through linear extrapolation from computable domains and refine the classification of sub-shock formation in binary gas mixtures. 
\end{abstract}

\keywords{discontinuous solutions; hyperbolic balance laws; machine learning; multi-temperature flows; rational extended thermodynamics; traveling waves}

\maketitle


The shock-structure problem deals with the transition process connecting the equilibrium states before and after a shock wave, and it is an important research subject in fluid dynamics and non-equilibrium thermodynamics. Particularly in polyatomic gases and mixtures of gases, due to the influence of internal molecular degrees of freedom and relaxation processes, a shock wave does not appear as an ideal discontinuous surface but as a structure with a finite thickness \cite{ruggeri2021book,madjarevic2014}.
In hyperbolic non-equilibrium thermodynamic models, the shock structure is not always obtained as a continuous solution. When the shock velocity exceeds the characteristic velocity of the system, the shock-structure solution becomes, in principle, singular. As a result, a discontinuous surface called a sub-shock may be formed \cite{ruggeri1993}.
It is proven that the shock-structure solution cannot be continuous if the shock speed is greater than the maximum characteristic velocity in the unperturbed state~\cite{boillat1998}. 
However, no mathematical proof exists for the sub-shock formation related to other characteristic velocities~\cite{Weiss1995,taniguchi2018}. 

In a binary mixture of gases, since the molecular masses and the specific heat ratios differ between the constituents, their characteristic velocities generally do not coincide, which implies that sub-shocks may be formed at different positions for each constituent \cite{conforto2017,bisi2014}. Ruggeri and Taniguchi \cite{ruggeri2021lincei,Ruggeri2022} have classified four regions in the plane of the unperturbed concentration $c_0$ and the unperturbed Mach number $M_0$ by the possibility of sub-shock formation. Ruggeri and Taniguchi \cite{Ruggeri2022} performed numerical calculations under representative conditions and showed that a sub-shock may not be formed in some cases even within the same region. 
However, in numerical calculations using discretization methods such as the finite difference method, sub-shocks appear as steep but continuous changes due to the influence of numerical viscosity \cite{leveque1992,Ruggeri2022}, making the quantitative determination of the formation boundary a long-standing challenge.

Mathematically, sub-shock onset corresponds to a dynamical-system bifurcation where the traveling-wave trajectory fails to traverse the sonic singularity smoothly~\cite{ruggeri1993,Weiss1995,Ruggeri2022}. Although genuine nonlinearity~\cite{lax1957} governs the local behavior of weak shocks, the dependence of the sub-shock amplitude on the unperturbed Mach number may also involve the geometry of the trajectories near the sonic singularity. As shown below, the nascent jump amplitude $\Delta U$ exhibits an approximately linear dependence, $\Delta U \propto (M_0 - M_0^{\mathrm{cr}})^\beta$ with $\beta \approx 1$, over a numerically accessible range near the critical Mach number $M_0^{\mathrm{cr}}$, providing an effective scaling law for estimating the sub-shock formation boundary.

Recently, physics-informed neural networks (PINNs) \cite{raissi2019} have emerged as a promising mesh-free approach for solving differential equations. Because a standard neural network outputs a smooth function, a single network cannot represent a genuine discontinuity without smearing it into a steep gradient. Although domain-decomposition variants such as XPINNs \cite{jagtap2020xpinn} and cPINNs \cite{jagtap2020cpinn} improve the resolution of localized steep gradients by partitioning the domain into predefined sub-domains with interface continuity conditions, they are not designed to track an a priori unknown discontinuous surface as a sharp jump.

In this study, we substantially extend the shock-fitting PINNs framework of Mogi et al.~\cite{mogi2026} to resolve the coupled shock structure of a binary polyatomic gas mixture free of numerical diffusion. Specifically, we connect multiple sub-networks across each sub-shock position, which is treated as a learnable free boundary governed by the Rankine--Hugoniot (RH) jump conditions, while embedding the conserved first integrals directly into the network outputs, adopting dynamic non-uniform collocation points clustered around the sub-shocks, and employing a two-stage Adam--self-scaled Broyden (SSBroyden) optimization strategy. By combining the resulting high-precision jump amplitudes with this effective near-critical linear scaling, we estimate the critical Mach number $M_0^{\mathrm{cr}}$ for sub-shock onset via extrapolation from safely computable supercritical regimes.

We consider a binary mixture of polyatomic gases governed by ideal-gas equations of state for each constituent ($\alpha = 1, 2$):
\begin{equation}
  p_\alpha = \frac{k_B}{m_\alpha} \rho_\alpha T_\alpha, \quad \epsilon_\alpha = \frac{1}{\gamma_\alpha - 1} \frac{k_B}{m_\alpha} T_\alpha \quad (\alpha = 1, 2),
  \label{eq:state_eq}
\end{equation}
where $\rho_\alpha$, $T_\alpha$, $p_\alpha$, $\epsilon_\alpha$, $\gamma_\alpha$, and $m_\alpha$ denote the mass density, temperature, pressure, specific internal energy, ratio of specific heats, and molecular mass of constituent $\alpha$, respectively, and $k_B$ is the Boltzmann constant.
In terms of the constituent velocities $v_\alpha$, the total mass density $\rho$, the mixture velocity $v$, and the diffusion velocities $u_\alpha$ are defined as \cite{ruggeri2007,Ruggeri2022}
\begin{equation}
  \rho = \rho_1 + \rho_2, \quad v = \frac{\rho_1 v_1 + \rho_2 v_2}{\rho}, \quad u_\alpha = v_\alpha - v \quad (\alpha = 1, 2). 
  \label{eq:mixture_vel}
\end{equation}

For a binary mixture of gases without chemical reactions, the governing equations of the one-dimensional multi-temperature Euler model are given by the balance laws of mass, momentum, and energy for each constituent based on the framework of rational extended thermodynamics (RET) as follows~\cite{ruggeri2007,ruggeri2021book,Ruggeri2022}:
\begin{align}
  &\frac{\partial \rho_1}{\partial t} + \frac{\partial (\rho_1 v_1)}{\partial x} = 0, \nonumber \\
  &\frac{\partial (\rho_1 v_1)}{\partial t} + \frac{\partial}{\partial x}(\rho_1 v_1^2 + p_1) = \hat{m}_1, \nonumber \\
  &\frac{\partial}{\partial t}(\rho_1 v_1^2 + 2\rho_1 \epsilon_1) + \frac{\partial}{\partial x}\left\{(\rho_1 v_1^2 + 2\rho_1 \epsilon_1 + 2p_1)v_1\right\} \nonumber \\
  &\quad = 2(\hat{e}_1 + \hat{m}_1 v), \nonumber \\
  &\frac{\partial \rho_2}{\partial t} + \frac{\partial (\rho_2 v_2)}{\partial x} = 0, \nonumber \\
  &\frac{\partial (\rho_2 v_2)}{\partial t} + \frac{\partial}{\partial x}(\rho_2 v_2^2 + p_2) = \hat{m}_2, \nonumber \\
  &\frac{\partial}{\partial t}(\rho_2 v_2^2 + 2\rho_2 \epsilon_2) + \frac{\partial}{\partial x}\left\{(\rho_2 v_2^2 + 2\rho_2 \epsilon_2 + 2p_2)v_2\right\} \nonumber \\
  &\quad = 2(\hat{e}_2 + \hat{m}_2 v).
  \label{eq:governing}
\end{align}
This system of field equations is Galilean-invariant, and the production terms $\hat{m}_\alpha$ and $\hat{e}_\alpha$ ($\alpha=1,2$) represent the exchange of momentum and energy arising from velocity and temperature differences between the constituents. Furthermore, it is compatible with the supplementary entropy law, and the expressions of $\hat{m}_1$ and $\hat{e}_1$ are obtained such that the entropy production is positive and
quadratic~\cite{ruggeri2007,ruggeri2021book,Ruggeri2022}:
\begin{equation}
  \hat{m}_1 = \psi \left( \frac{u_2}{T_2} - \frac{u_1}{T_1} \right), \quad \hat{e}_1 = \theta \left( \frac{1}{T_1} - \frac{1}{T_2} \right), 
  \label{eq:production_phys}
\end{equation}
where $\psi$ and $\theta$ ($\psi, \theta > 0$) are, respectively, the phenomenological coefficients for the relaxation of momentum and energy. From the total conservation laws of momentum and energy, the interactions between the constituents satisfy $\hat{m}_1 + \hat{m}_2 = 0$ and $\hat{e}_1 + \hat{e}_2 = 0$.

The shock-structure solution is a traveling-wave solution that depends on a single variable $z = x - s t$, with $s$ being the shock velocity, and connects equilibrium states before and after a shock wave. 
We call the equilibrium state before and far from a shock wave at $z\rightarrow \infty$ the unperturbed state and denote the quantities evaluated in the unperturbed state with subscript $0$. 
Without loss of generality, due to Galilean invariance, we choose the unperturbed velocity as $v_0=0$. 
Similarly, we call the equilibrium state after and far from a shock wave at $z\rightarrow -\infty$ the perturbed state and denote the quantities evaluated in the perturbed state by the subscript $\mathrm{I}$.  
The relationship between the unperturbed and perturbed states is obtained from the RH conditions for the equilibrium subsystem \cite{Ruggeri2022}.

Let $\rho_0$, $T_0$, $m_0$, and $\gamma_0$ be the density, temperature, average molecular mass, and the specific heat ratio in the unperturbed equilibrium state, respectively. The unperturbed sound velocity $a_0$ of the mixture is defined by~\cite{ruggeri2007,Ruggeri2022}
\begin{align}
  a_0 &= \sqrt{\gamma_0 \frac{k_B}{m_0} T_0}, \nonumber \\
  \frac{1}{m_0} &= \frac{c_0}{m_1} + \frac{1 - c_0}{m_2} = \frac{c_0 + \mu(1 - c_0)}{m_1}, \nonumber \\
  \gamma_0 &= \frac{-c_0 \gamma_1 (\gamma_2 - 1) + (c_0 - 1)(\gamma_1 - 1)\gamma_2 \mu}{c_0(1 - \gamma_2) + (c_0 - 1)(\gamma_1 - 1)\mu}, 
  \label{eq:sound_speed_0}
\end{align}
where $c_0 = \rho_{10}/\rho_0$ and $\mu = m_1/m_2$ ($0 < \mu \le 1$) are the mass concentration of constituent 1 and the molecular mass ratio.

The unperturbed Mach number is given by $M_0=(s-v_0)/a_0$.
For convenience, we convert each physical quantity into the following dimensionless variables:
\begin{align}
  \hat{\rho}_\alpha &= \frac{\rho_\alpha}{\rho_0}, \quad \hat{v}_\alpha = \frac{v_\alpha}{a_0}, \quad \hat{T}_\alpha = \frac{T_\alpha}{T_0}, \nonumber \\
  \hat{x} &= \frac{x}{a_0 t_c}, \quad \hat{t} = \frac{t}{t_c}, \quad \hat{z} = \frac{z}{a_0 t_c} \left(= \hat{x} - M_0 \hat{t}\right)  \quad (\alpha = 1, 2), 
  \label{eq:nondimensional_vars}
\end{align}
where $t_c$ is the characteristic time for numerical computation. 
Furthermore, the dimensionless phenomenological coefficients corresponding to $\psi$ and $\theta$ in Eq.~\eqref{eq:production_phys} are defined as follows:
\begin{equation}
  \hat{\psi} = \frac{t_c}{\rho_0 T_0} \psi, \quad \hat{\theta} = \frac{t_c}{\rho_0 \frac{k_B}{m_0} T_0^2} \theta. 
  \label{eq:nondimensional_relax}
\end{equation}

The governing equations described by the partial differential equations \eqref{eq:governing} reduce to the following system of ordinary differential equations (ODEs) with respect to $\hat{z}$ using dimensionless variables \cite{Ruggeri2022}:
\begin{align}
  &\hat{\rho}_1 (\hat{v}_1 - M_0) = - c_0 M_0, \nonumber \\
  &\hat{\rho}_2 (\hat{v}_2 - M_0) = - (1-c_0) M_0, \nonumber \\
  &\sum_{\alpha=1}^{2} \hat{\rho}_{\alpha} \left( \hat{v}_{\alpha}^2 - M_0 \hat{v}_{\alpha} + \frac{m_0 \hat{T}_{\alpha}}{\gamma_0 m_{\alpha}} \right) = \frac{1}{\gamma_0}, \nonumber \\
  &\sum_{\alpha=1}^{2} \left\{ \hat{\rho}_{\alpha} \hat{v}_{\alpha}^2 (\hat{v}_{\alpha} - M_0) + \frac{2 m_0 \hat{\rho}_{\alpha} \hat{T}_{\alpha} (\gamma_{\alpha} \hat{v}_{\alpha} - M_0)}{\gamma_0 (\gamma_{\alpha} - 1) m_{\alpha}} \right\} \nonumber \\
  &\quad = - \frac{2 m_0 M_0}{\gamma_0} \left\{ \frac{c_0}{(\gamma_1 - 1) m_1} + \frac{1 - c_0}{(\gamma_2 - 1) m_2} \right\}, \nonumber \\
  &\frac{d}{d\hat{z}} \left\{ \hat{\rho}_1 \left( \hat{v}_1^2 - M_0 \hat{v}_1 + \frac{m_0 \hat{T}_1}{\gamma_0 m_1} \right) \right\} \nonumber \\
  &\quad = -\frac{\hat{\psi}(\hat{\rho}_1 \hat{T}_1 + \hat{\rho}_2 \hat{T}_2)(\hat{v}_1 - \hat{v}_2)}{(\hat{\rho}_1 + \hat{\rho}_2)\hat{T}_1 \hat{T}_2}, \nonumber \\
  &\frac{d}{d\hat{z}} \left\{ \hat{\rho}_1 \hat{v}_1^2 (\hat{v}_1 - M_0) + \frac{2 m_0 \hat{\rho}_1 \hat{T}_1 (\gamma_1 \hat{v}_1 - M_0)}{\gamma_0 (\gamma_1 - 1) m_1} \right\} \nonumber \\
  &\quad = -\frac{2\hat{\theta}(\hat{T}_1 - \hat{T}_2)}{\gamma_0 \hat{T}_1 \hat{T}_2} - \frac{2\hat{\psi}(\hat{\rho}_1 \hat{T}_1 + \hat{\rho}_2 \hat{T}_2)(\hat{v}_1 - \hat{v}_2)(\hat{\rho}_1 \hat{v}_1 + \hat{\rho}_2 \hat{v}_2)}{(\hat{\rho}_1 + \hat{\rho}_2)^2 \hat{T}_1 \hat{T}_2}.
  \label{eq:ode}
\end{align}
Note that from Eq.~\eqref{eq:sound_speed_0}, the mass ratios are expressed in terms of the dimensionless parameters $c_0$ and $\mu$ as $m_0/m_1 = 1/\{c_0 + \mu(1-c_0)\}$ and $m_0/m_2 = \mu/\{c_0 + \mu(1-c_0)\}$.
As shown in Eq.~\eqref{eq:ode}$_{1-4}$, we have integrated the conservation laws  (the mass of each constituent, the total momentum, and the total energy) and derived four algebraic conservation laws~\cite{Ruggeri2022}. 

We have confirmed that the predictions obtained by extending the shock-fitting PINNs architecture of Mogi et al.~\cite{mogi2026} agree well with the previous results reported in Ref.~\onlinecite{Ruggeri2022}  across all four regions, except in the immediate vicinity of sub-shocks.
Hereafter, as a representative case, we consider Region~IV of Case~B1~\cite{Ruggeri2022}.
In this region, a sub-shock in constituent~1 always appears due to the theorem in Ref.~\onlinecite{boillat1998}. In contrast, although the necessary condition for sub-shock formation in constituent~2 is satisfied, a sub-shock may or may not emerge depending on the Mach number.

Following Mogi et al.~\cite{mogi2026}, we represent solutions containing sub-shocks in Region IV by dividing the computational domain at the sub-shock positions and assigning an independent neural network to each sub-domain. We place the sub-shock of constituent 1 at $\hat{z} = \hat{z}_{\mathrm{R}}$ and that of constituent 2 at $\hat{z} = \hat{z}_{\mathrm{s}} < \hat{z}_{\mathrm{R}}$. Since the traveling-wave solution is invariant under translation in $\hat{z}$, we fix $\hat{z}_{\mathrm{R}} = 0$, while $\hat{z}_{\mathrm{s}}$ is treated as a learnable parameter with the initial value $-0.5$, optimized together with the network parameters. For $\hat{z} \ge \hat{z}_{\mathrm{R}}$, the solution is the constant unperturbed state, and therefore neither a neural network nor a loss term is needed in that region. Accordingly, we set the computational domain for the neural networks to $\hat{z} \in [\hat{z}_{\mathrm{L}}, \hat{z}_{\mathrm{R}}]$ with $\hat{z}_{\mathrm{L}} = -200$, and divide it at $\hat{z} = \hat{z}_{\mathrm{s}}$ into two sub-domains, $[\hat{z}_{\mathrm{L}}, \hat{z}_{\mathrm{s}}]$ and $[\hat{z}_{\mathrm{s}}, \hat{z}_{\mathrm{R}}]$. We assign independent neural networks to the left and right sub-domains, and denote the velocities predicted by the left and right networks by $(\hat{v}_1^{(\mathrm{L})}, \hat{v}_2^{(\mathrm{L})})$ and $(\hat{v}_1^{(\mathrm{R})}, \hat{v}_2^{(\mathrm{R})})$, respectively.

Each sub-network in our PINNs framework is a fully connected neural network consisting of an input layer, four hidden layers with $30$ neurons each, and an output layer. The activation function of the hidden layers is $\tanh$. We use PyTorch \cite{paszke2019} for the implementation, and the derivatives of the outputs with respect to the input $\hat{z}$ are evaluated by automatic differentiation \cite{baydin2018}. All computations are performed in double-precision (64-bit) arithmetic. Each network has a scalar input $\hat{z}$ and a two-dimensional output $(\hat{v}_1, \hat{v}_2)$; that is, only the velocities of the two constituents are learned directly. The remaining four quantities $\hat{\rho}_1$, $\hat{\rho}_2$, $\hat{T}_1$, and $\hat{T}_2$ are determined from $\hat{v}_1$ and $\hat{v}_2$ by the algebraic relations in Eq.~\eqref{eq:ode}$_{1-4}$. The weights of the output layer are initialized with small values (Xavier normal distribution with gain $0.01$), and its biases are initialized to an initial guess for the velocities, as specified in the architecture description below. 

The two remaining balance equations in Eq.~\eqref{eq:ode}$_{5-6}$ are used to define the residuals: 
\begin{align}
  &\mathcal{R}_{\mathrm{m}}(\hat{z}) = \frac{d}{d\hat{z}}\left\{ \hat{\rho}_1 \left( \hat{v}_1^2 - M_0 \hat{v}_1 + \frac{m_0 \hat{T}_1}{\gamma_0 m_1} \right) \right\} \nonumber \\
  &\quad + \frac{\hat{\psi}(\hat{\rho}_1 \hat{T}_1 + \hat{\rho}_2 \hat{T}_2)(\hat{v}_1 - \hat{v}_2)}{(\hat{\rho}_1 + \hat{\rho}_2)\hat{T}_1 \hat{T}_2},  \label{eq:Rm}\\
  &\mathcal{R}_{\mathrm{e}}(\hat{z}) = \frac{d}{d\hat{z}}\left\{ \hat{\rho}_1 \hat{v}_1^2 (\hat{v}_1 - M_0) + \frac{2 m_0 \hat{\rho}_1 \hat{T}_1 (\gamma_1 \hat{v}_1 - M_0)}{\gamma_0 (\gamma_1 - 1) m_1} \right\} \nonumber \\
  &\quad +\frac{2\hat{\theta}(\hat{T}_1 - \hat{T}_2)}{\gamma_0 \hat{T}_1 \hat{T}_2} 
  + \frac{2\hat{\psi}(\hat{\rho}_1 \hat{T}_1 + \hat{\rho}_2 \hat{T}_2)(\hat{v}_1 - \hat{v}_2)(\hat{\rho}_1 \hat{v}_1 + \hat{\rho}_2 \hat{v}_2)}{(\hat{\rho}_1 + \hat{\rho}_2)^2 \hat{T}_1 \hat{T}_2}.
   \label{eq:Re}
\end{align}
The derivatives with respect to $\hat{z}$ are computed by automatic differentiation through the algebraic relations in Eq.~\eqref{eq:ode}.

The evaluation points (collocation points) $\hat{z}_j$ ($j = 1, 2, \dots, N_{\mathrm{c}}$) are placed densely in the vicinity of $\hat{z}_{\mathrm{s}}$ and sparsely away from it. In the left sub-domain, we place 500 points uniformly in the dense region $\hat{z}_{\mathrm{s}} - 5 \le \hat{z} \le \hat{z}_{\mathrm{s}}$ and 200 points uniformly in the sparse region $\hat{z}_{\mathrm{L}} \le \hat{z} < \hat{z}_{\mathrm{s}} - 5$ ($N_{\mathrm{L}} = 700$), and in the right sub-domain we place $N_{\mathrm{R}} = 101$ points uniformly in $\hat{z}_{\mathrm{s}} \le \hat{z} \le \hat{z}_{\mathrm{R}}$ ($N_{\mathrm{L}} + N_{\mathrm{R}} = N_{\mathrm{c}}$). These points are positioned relative to $\hat{z}_{\mathrm{s}}$ and move together with it during training. The output biases of the left network are initialized to the velocity $\hat{v}_{\mathrm{I}}$ of the perturbed equilibrium state, and those of the right network are initialized to $(\hat{v}_{1*}, 0)$, where $0$ is the velocity of constituent 2 in the unperturbed state and $\hat{v}_{1*}$ is the velocity of constituent 1 just behind its sub-shock determined from the unperturbed state ($\hat{v}_{10} = 0$, $\hat{T}_{10} = 1$) via the RH jump condition for constituent 1 \cite{Ruggeri2022}:
\begin{equation}
  \hat{v}_{1*} = \frac{2 M_0}{\gamma_1 + 1}
  \left( 1 - \frac{\gamma_1 m_0}{\gamma_0 m_1 M_0^2} \right).
  \label{eq:v1_star}
\end{equation}

The loss function is defined as the sum of the following three terms:
\begin{equation}
  \mathcal{L} = \mathcal{L}_{\mathrm{ODE}} + \mathcal{L}_{\mathrm{BC}} + \mathcal{L}_{\mathrm{RH}}.
  \label{eq:loss_total}
\end{equation}
Here, $\mathcal{L}_{\mathrm{ODE}}$ is given by the sum of the mean squared residuals of the governing equations \eqref{eq:Rm} and \eqref{eq:Re} evaluated by the two neural networks at the evaluation points $\hat{z}_j$:
\begin{equation}
  \begin{split}
    \mathcal{L}_{\mathrm{ODE}} &= \frac{1}{N_{\mathrm{L}}} \sum_{j=1}^{N_{\mathrm{L}}} \left\{ \left(\mathcal{R}_{\mathrm{m}}^{(\mathrm{L})}(\hat{z}_j)\right)^2 + \left(\mathcal{R}_{\mathrm{e}}^{(\mathrm{L})}(\hat{z}_j)\right)^2 \right\} \\
    &\quad + \frac{1}{N_{\mathrm{R}}} \sum_{j=N_{\mathrm{L}}+1}^{N_{\mathrm{c}}} \left\{ \left(\mathcal{R}_{\mathrm{m}}^{(\mathrm{R})}(\hat{z}_j)\right)^2 + \left(\mathcal{R}_{\mathrm{e}}^{(\mathrm{R})}(\hat{z}_j)\right)^2 \right\},
  \end{split}
  \label{eq:loss_ode}
\end{equation}
where the quantities with superscripts $(\mathrm{L})$ and $(\mathrm{R})$ represent the residuals obtained from the left and right neural networks, respectively, and $\hat{z}_j$ denotes the $j$-th evaluation point located in the left sub-domain $[\hat{z}_{\mathrm{L}}, \hat{z}_{\mathrm{s}}]$ for $j = 1, \dots, N_{\mathrm{L}}$ and in the right sub-domain $[\hat{z}_{\mathrm{s}}, \hat{z}_{\mathrm{R}}]$ for $j = N_{\mathrm{L}}+1, \dots, N_{\mathrm{c}}$.

At $\hat{z} = \hat{z}_{\mathrm{R}}$, the velocities satisfy $\hat{v}_1 = \hat{v}_{1*}$ given by Eq.~\eqref{eq:v1_star} and $\hat{v}_2 = 0$, whereas at $\hat{z} = \hat{z}_{\mathrm{L}}$ both constituents approach the perturbed equilibrium velocity $\hat{v}_{\mathrm{I}} = 2(M_0^2 - 1)/\{(\gamma_0 + 1)M_0\}$ \cite{Ruggeri2022}.
The boundary loss $\mathcal{L}_{\mathrm{BC}}$ is expressed as
\begin{equation}
  \begin{split}
    \mathcal{L}_{\mathrm{BC}} = W_{\mathrm{BC}} \Biggl\{
      &\left(\hat{v}_1^{(\mathrm{R})}(\hat{z}_{\mathrm{R}}) - \hat{v}_{1*}\right)^2
      + \left(\hat{v}_2^{(\mathrm{R})}(\hat{z}_{\mathrm{R}}) \right)^2 \\
      &+ \left(\hat{v}_1^{(\mathrm{L})}(\hat{z}_{\mathrm{L}}) - \hat{v}_{\mathrm{I}}\right)^2
      + \left(\hat{v}_2^{(\mathrm{L})}(\hat{z}_{\mathrm{L}}) - \hat{v}_{\mathrm{I}}\right)^2
    \Biggr\},
  \end{split}
  \label{eq:loss_bc}
\end{equation}
where $W_{\mathrm{BC}}$ is the weight of the loss for the boundary conditions.

At the internal sub-shock position $\hat{z} = \hat{z}_{\mathrm{s}}$, constituent 1 is continuous, whereas constituent 2 may undergo a sub-shock satisfying the RH jump conditions for constituent 2 \cite{Ruggeri2022}. To enforce these compatibility conditions, we define $\mathcal{L}_{\mathrm{RH}}$ as
\begin{equation}
  \mathcal{L}_{\mathrm{RH}} = W_{\mathrm{RH}} \Bigl\{ \left(\hat{v}_1^{(\mathrm{L})}(\hat{z}_{\mathrm{s}}) - \hat{v}_1^{(\mathrm{R})}(\hat{z}_{\mathrm{s}})\right)^2 + \left(\hat{v}_2^{(\mathrm{L})}(\hat{z}_{\mathrm{s}}) - \hat{v}_{2-}\right)^2 \Bigr\},
  \label{eq:loss_rh}
\end{equation}
where $W_{\mathrm{RH}}$ is the weight of the loss for the RH conditions, and $\hat{v}_{2-}$ is the dimensionless velocity of constituent 2 just behind the sub-shock given by the RH jump condition for constituent 2 \cite{Ruggeri2022}:
\begin{equation}
  \hat{v}_{2-} = \hat{v}_{2+} + \frac{2(M_0 - \hat{v}_{2+})}{\gamma_2 + 1} \left[ 1 - \frac{\gamma_2 m_0 \hat{T}_{2+}}{\gamma_0 m_2 (M_0 - \hat{v}_{2+})^2} \right],
  \label{eq:v2_minus}
\end{equation}
where $\hat{v}_{2+} = \hat{v}_2^{(\mathrm{R})}(\hat{z}_{\mathrm{s}})$ and $\hat{T}_{2+}$ are, respectively, the dimensionless velocity and temperature of constituent 2 just ahead of the sub-shock, with $\hat{T}_{2+}$ evaluated via the algebraic conservation laws in Eq.~\eqref{eq:ode}$_{1-4}$. The position $\hat{z}_{\mathrm{s}}$ enters the loss function through the evaluation points and the compatibility conditions at $\hat{z}_{\mathrm{s}}$, and it is therefore determined through minimization of $\mathcal{L}$.

The network parameters are first optimized by Adam \cite{kingma2015} for 500 iterations with a learning rate of $1.0\times 10^{-3}$. We then switch to SSBroyden \cite{kiyani2025}, a quasi-Newton method belonging to the self-scaled Broyden family \cite{albaali2014,albaali2005}, in which the update of the approximate inverse Hessian is dynamically rescaled using the gradient information of previous iterations. Quasi-Newton methods have been shown to improve the accuracy of PINNs considerably \cite{urban2024}, and SSBroyden has been reported to outperform Adam, BFGS, and L-BFGS \cite{kiyani2025}. In the present problem, the total loss after the Adam iterations is of the order of $10^{-5}$, and SSBroyden reduces it further to $10^{-9}$. We use the implementation of the Python library \texttt{scimba} with a learning rate of $0.01$. The optimization is terminated when the total loss falls below $10^{-9}$ or when the number of SSBroyden iterations reaches $10^{4}$. The weights of the loss terms are set to unity, $W_{\mathrm{BC}} = W_{\mathrm{RH}} = 1$.
Furthermore, the dimensionless parameters are set to $\hat{\psi} = 0.1$, $\hat{\theta} = 0.1$,  $\gamma_1=7/6$, $\gamma_2=5/3$, and $\mu=0.55$. 

\begin{figure}[tbp]
  \centering
  \includegraphics[width=\linewidth]{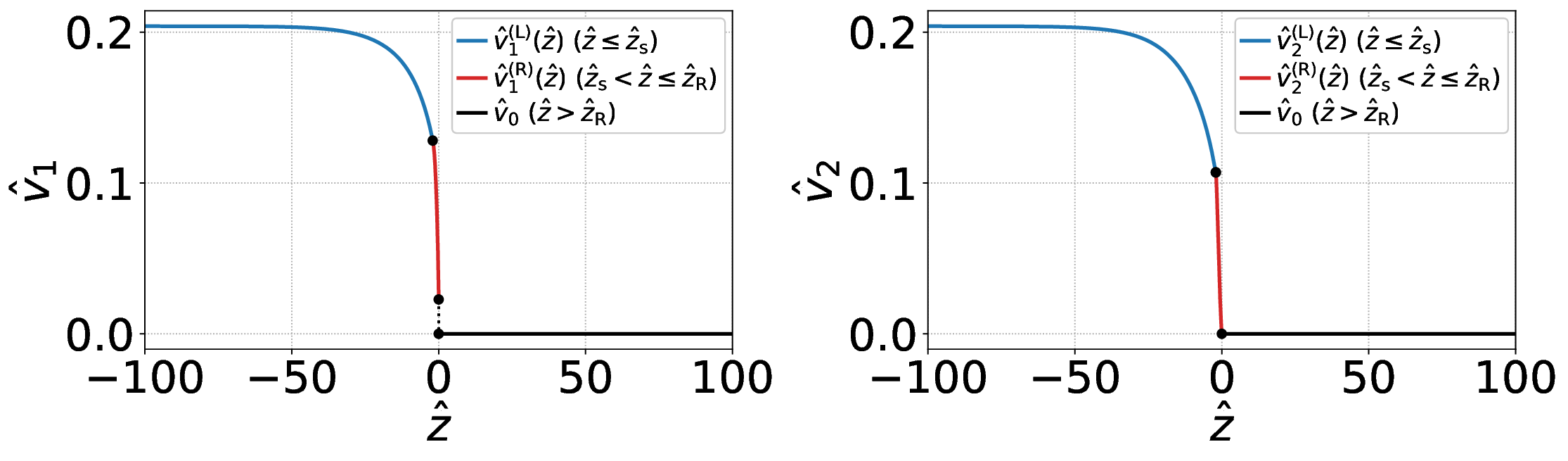}
  \caption{Shock-wave profiles calculated by PINNs for $c_0=0.5$, $M_0=1.120$. A sub-shock is formed only in constituent 1 at $\hat{z}=\hat{z}_{\mathrm{R}}=0$, whereas no sub-shock is formed in constituent 2 at $\hat{z}=\hat{z}_{\mathrm{s}}$, resulting in a continuous profile for constituent 2.}
  \label{fig:result_region4_star}
\end{figure}

As a typical example without sub-shock for constituent 2, we show the shock structure for $c_0=0.5$ and $M_0=1.120$ in Fig.~\ref{fig:result_region4_star}. The training converged in $1927$ epochs ($500$ Adam iterations and $1427$ SSBroyden iterations). Although the multi-network architecture is used, the states of constituent 2 immediately ahead of and behind $\hat{z}=\hat{z}_{\mathrm{s}}\approx -2.05$ virtually coincide (the difference is on the order of $10^{-5}$); thus, a sub-shock is formed only in constituent 1 at $\hat{z}=\hat{z}_{\mathrm{R}}=0$, whereas a continuously connected profile is obtained for constituent 2.
This result demonstrates that the singular point becomes a regular singular point \cite{Ruggeri2022}, and the present formulation automatically recovers continuous solutions without requiring a priori knowledge of sub-shock existence.

\begin{figure}[tbp]
  \centering
  \includegraphics[width=\linewidth]{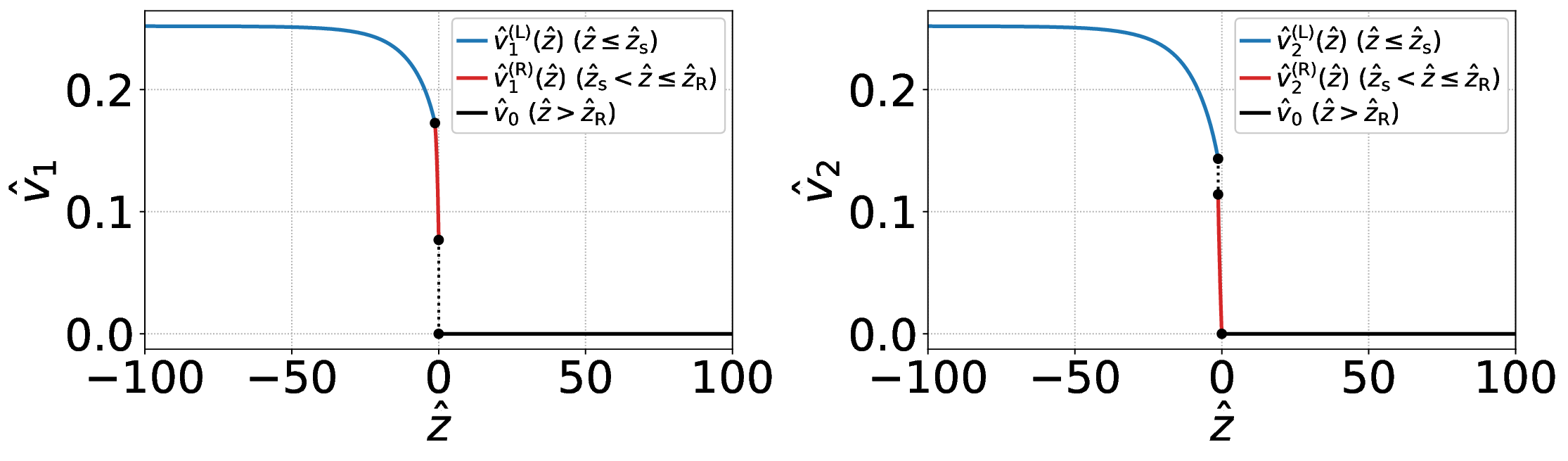}
  \caption{Shock-wave profiles calculated by PINNs for $c_0=0.5$, $M_0=1.150$. A sub-shock is formed in each constituent.}
  \label{fig:result_region4}
\end{figure}

Another example of the shock structure with multiple sub-shocks for $c_0=0.5$ and $M_0=1.150$ is shown in Fig.~\ref{fig:result_region4}. The training converged in $1589$ epochs ($500$ Adam iterations and $1089$ SSBroyden iterations), and a discontinuous shock structure is obtained in which a sub-shock is formed in each constituent: the sub-shock of constituent 2 at $\hat{z}=\hat{z}_{\mathrm{s}}\approx -1.26$ and that of constituent 1 at $\hat{z}=\hat{z}_{\mathrm{R}}=0$.
These figures clearly show the usefulness of the present approach for obtaining the shock structure with sub-shock formation. 

\begin{figure}[tbp]
  \centering
  \includegraphics[width=\linewidth]{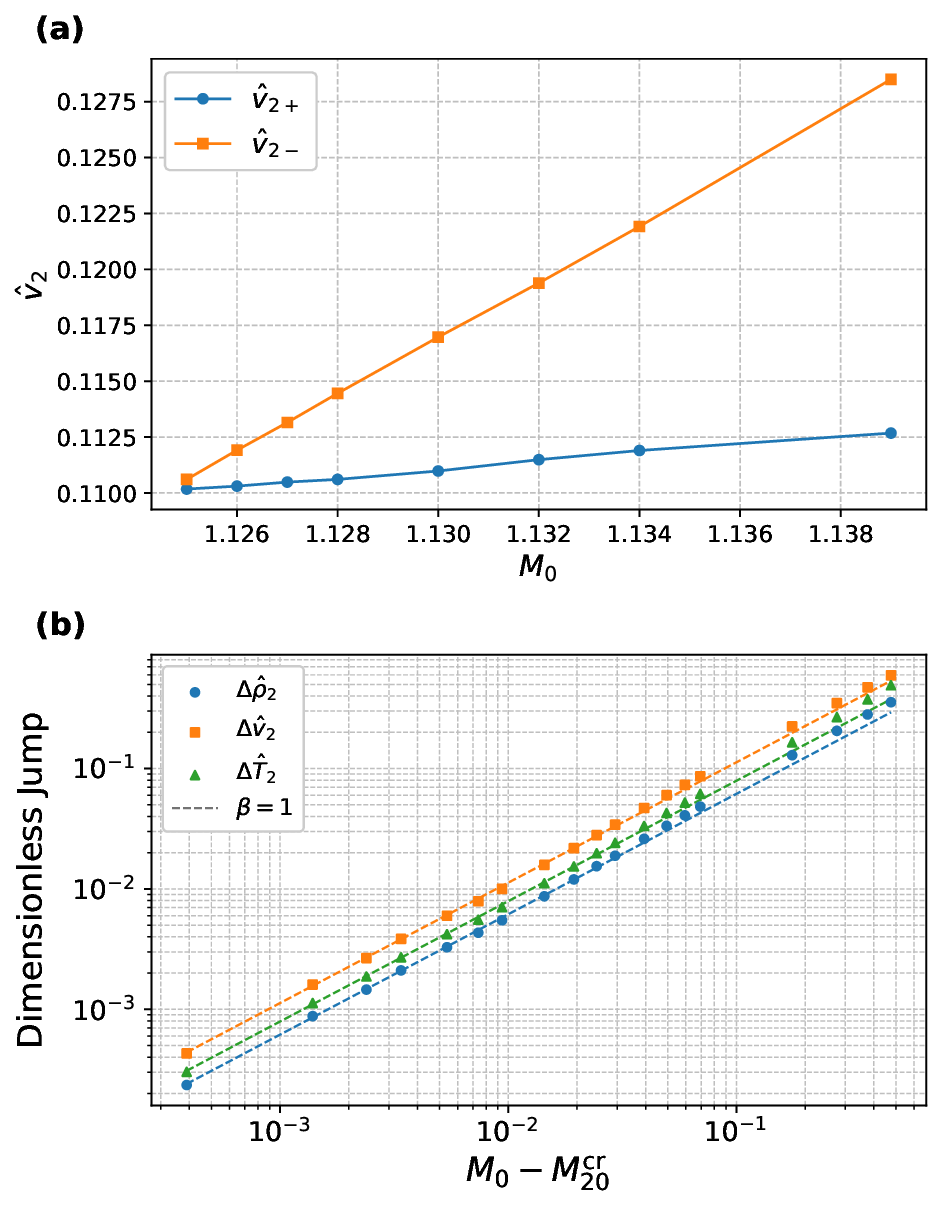}
  \vspace{-0.4em}
  \caption{Mach-number dependence near the estimated threshold $M_{20}^{\mathrm{cr}} = 1.1246$ at $c_0 = 0.5$: (a) $\hat{v}_2$ ahead of and behind the sub-shock versus $M_0$, and (b) log--log plot of $\Delta\hat{\rho}_2$, $\Delta\hat{v}_2$, and $\Delta\hat{T}_2$ versus $M_0 - M_{20}^{\mathrm{cr}}$ with reference lines of slope $\beta = 1$ illustrating the effective linear behavior in the investigated range.}
  \label{fig:mach_dependence}
\end{figure}

As a next step, to identify the sub-shock formation boundary of constituent 2, we examine the Mach-number dependence of the jump quantities across the sub-shock. In the case of $c_0 = 0.5$, we obtain the estimated critical Mach number $M_{20}^{\mathrm{cr}} = 1.1246$ by linearly extrapolating the velocity jump $\Delta\hat{v}_2 \equiv \hat{v}_{2-} - \hat{v}_{2+}$ to zero using the four data points closest to the boundary. Figure~\ref{fig:mach_dependence}(a) shows $\hat{v}_2$ immediately ahead of and behind the sub-shock on a linear scale, illustrating the bifurcation from a continuous profile to a discontinuous solution near $M_{20}^{\mathrm{cr}}$, where the jump amplitude grows approximately linearly over the investigated near-critical range.

To examine the scaling behavior above $M_{20}^{\mathrm{cr}}$, Fig.~\ref{fig:mach_dependence}(b) presents a log-log plot of the dimensionless jump amplitudes $\Delta\hat{\rho}_2$, $\Delta\hat{v}_2$, and $\Delta\hat{T}_2$ versus $M_0 - M_{20}^{\mathrm{cr}}$, together with reference dashed lines of fixed slope $\beta = 1$ fitted to the four points closest to the boundary, illustrating the effective linear behavior. Not only $\Delta\hat{v}_2$ used for the extrapolation, but also $\Delta\hat{\rho}_2$ and $\Delta\hat{T}_2$ align closely with the parallel reference lines of slope $\beta = 1$ across the investigated near-critical window before higher-order nonlinearities appear at larger $M_0$. This variable-independent collapse indicates that the extracted value of $M_{20}^{\mathrm{cr}}$ characterizes the underlying bifurcation consistently across flow variables. Unlike conventional grid-based schemes where numerical viscosity smears nascent discontinuities into smooth gradients~\cite{leveque1992}, the present shock-fitting PINNs framework enforces the RH jump conditions directly at the free boundary, resolving minute sub-shocks well inside this near-critical regime.

\begin{figure}[tbp]
  \centering
  \includegraphics[width=0.8\linewidth]{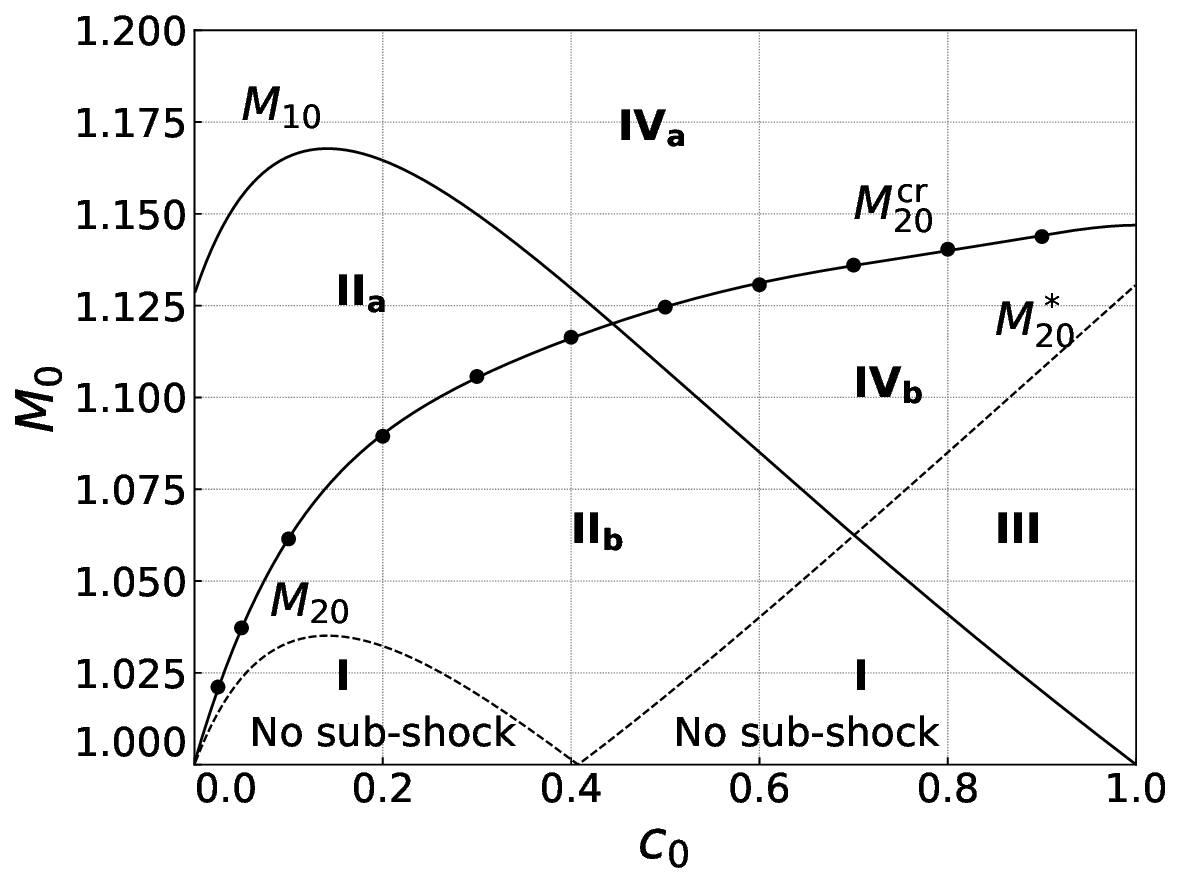}
  \vspace{-0.4em}
  \caption{Refined sub-shock classification diagram in the $(c_0, M_0)$ plane for Case B1. The boundary $M_{20}^{\mathrm{cr}}$ obtained via linear extrapolation of the PINN results (solid curve with circles) subdivides Regions II and IV into Regions $\mathrm{II_a}$, $\mathrm{II_b}$ and $\mathrm{IV_a}$, $\mathrm{IV_b}$.}
  \label{fig:refined_boundary}
\end{figure}

Applying the same linear extrapolation of $\Delta\hat{v}_2$ to zero using the four data points closest to the boundary for each concentration $c_0$ yields the estimated sub-shock formation boundary $M_{20}^{\mathrm{cr}}$ of constituent 2 shown in Fig.~\ref{fig:refined_boundary}. Although varying the number of extrapolation points between three and five causes negligible changes within the present dataset, it should be noted that the accuracy of linear extrapolation generally depends on the selected fitting interval when the exact asymptotic exponent close to the threshold is not known \textit{a priori}.
Note that in Region~II, where constituent~1 remains continuous, the same two-domain PINNs formulation is applied by fixing $\hat{z}_{\mathrm{s}} = 0$ and imposing the unperturbed equilibrium state for both constituents at a sufficiently distant right boundary $\hat{z}_{\mathrm{R}} > 0$~\cite{mogi2026}.
Here, $M_{10}$ and $M_{20}$ are the Mach numbers at which the shock velocity $s$ coincides with the characteristic velocities of constituents $1$ and $2$ in the unperturbed state, whereas $M_{20}^*$ is the Mach number at which $s$ coincides with the characteristic velocity of constituent $2$ in the perturbed state \cite{Ruggeri2022}.
As shown in Fig.~\ref{fig:refined_boundary}, the obtained sub-shock formation boundary $M_{20}^{\mathrm{cr}}$ subdivides Regions II and IV of the previous classification diagram \cite{Ruggeri2022} into Regions $\mathrm{II_a}$, $\mathrm{II_b}$ and Regions $\mathrm{IV_a}$, $\mathrm{IV_b}$, respectively: in Regions $\mathrm{II_a}$ and $\mathrm{IV_a}$ ($M_0 > M_{20}^{\mathrm{cr}}$), a sub-shock is formed in constituent 2 (together with that in constituent 1 in Region $\mathrm{IV_a}$), whereas in Regions $\mathrm{II_b}$ and $\mathrm{IV_b}$ ($M_0 < M_{20}^{\mathrm{cr}}$), no sub-shock is formed in constituent 2 despite the necessary condition being satisfied.

In summary, we have resolved the coupled shock structure of a binary polyatomic gas mixture using shock-fitting PINNs equipped with conserved first integrals and two-stage Adam--SSBroyden optimization. The present results demonstrate the effectiveness of shock-fitting PINNs in resolving small sub-shocks without numerical diffusion and in estimating the sub-shock formation boundaries $M_{20}^{\mathrm{cr}}$ via effective near-critical linear extrapolation to refine the classification diagram in the $(c_0, M_0)$ plane. The same procedure can be applied directly to the remaining parameter regimes in Ref.~\cite{Ruggeri2022}, while a detailed mathematical investigation of the exact asymptotic scaling law, its relation to the eigenstructure of sonic singularities, and the selection mechanism of the critical Mach number will be the subject of future work.

\bigskip

\noindent\textbf{Research ethics:} Not applicable.

\noindent\textbf{Informed consent:} Not applicable.

\noindent\textbf{Author contributions:} All authors have accepted responsibility for the entire content of this manuscript and approved its submission.

\noindent\textbf{Use of Large Language Models, AI and Machine Learning Tools:} PyTorch-based physics-informed neural networks were used as the numerical methodology, and Google Gemini was used for minor code refactoring and language polishing, with all outputs verified by the authors.

\noindent\textbf{Conflict of interest:} The authors state no conflict of interest.

\noindent\textbf{Research funding:} JSPS KAKENHI (Grant No. JP26K14857).

\noindent\textbf{Data availability:} The data that support the findings of this study are available from the corresponding author upon reasonable request.

\end{document}